\documentclass[twocolumn,journal]{IEEEtran}

\usepackage{amsfonts}
\usepackage{amsmath}
\usepackage{amsthm}
\usepackage{amssymb}
\usepackage{graphicx}
\usepackage[T1]{fontenc}
\usepackage[utf8]{inputenc}
\usepackage{supertabular}
\usepackage{longtable}
\usepackage[usenames,dvipsnames]{color}
\usepackage{bbm}
\usepackage{fancyhdr}
\usepackage{breqn}
\usepackage{fixltx2e}
\usepackage{capt-of}
\usepackage{endnotes}
\usepackage{tikz}
\usetikzlibrary{matrix}
\usepackage{endnotes}
\usepackage{soul}
\usepackage{marginnote}

\newcommand{\mathsym}[1]{}
\newcommand{\unicode}[1]{}

\usepackage{hyperref}

\usepackage{graphicx}
\graphicspath{{figures/}{/Users/nntaleb/Dropbox/Latex/SilentRisk/}}
 
\usepackage[framemethod=TikZ]{mdframed}
\usepackage[framemethod=TikZ]{mdframed}
\usepackage{framed}
\usepackage{enumitem}

\graphicspath{{figures/}{/Users/nntaleb/Dropbox/Latex/Collectednew/}}
\mdfsetup{%
nobreak=false,
   middlelinecolor=black,
   middlelinewidth=1pt,
   backgroundcolor=yellow!20,
   roundcorner=3pt}

\mdtheorem[nobreak=true,outerlinewidth=1,%leftmargin=40,rightmargin=40,
backgroundcolor=yellow!50, outerlinecolor=black,innertopmargin=0pt,splittopskip=\topskip,skipbelow=\baselineskip, skipabove=\baselineskip,ntheorem,roundcorner=5pt,font=\itshape]{theorem}{Theorem}

\mdtheorem[nobreak=true,outerlinewidth=1,%leftmargin=40,rightmargin=40,
backgroundcolor=gray!10, outerlinecolor=black,innertopmargin=0pt,splittopskip=\topskip,skipbelow=\baselineskip, skipabove=\baselineskip,ntheorem,roundcorner=5pt,font=\itshape]{remark}{Remark}

\mdtheorem[nobreak=true,outerlinewidth=1,%leftmargin=40,rightmargin=40,
backgroundcolor=yellow!50, outerlinecolor=black,innertopmargin=5pt,splittopskip=\topskip,skipbelow=\baselineskip, skipabove=\baselineskip,ntheorem,roundcorner=5pt,font=\itshape]{background}{Background}

\usepackage{hyperref}
\title{Heritability Under Environmental Heterogeneity: A Correction to Falconer's Formula}
\author{
\IEEEauthorblockN{
Nassim Nicholas Taleb\IEEEauthorrefmark{1}\IEEEauthorrefmark{2},
Pierre Zalloua\IEEEauthorrefmark{3},
}
\\
\IEEEauthorblockA{\IEEEauthorrefmark{1}
School of Engineering, American University of Beirut, Beirut, Lebanon}
\\
\IEEEauthorblockA{\IEEEauthorrefmark{3}
Medical School, University of Balamand, Koura, Lebanon}
\\
\IEEEauthorblockA{\IEEEauthorrefmark{2}
Universa Investments\\
}
\thanks{\color{Brown} nnt1@NYU.edu}}

\begin{document}
\maketitle

\section*{Abstract and Introduction}

\begin{mdframed}
This note provides a mathematical modification to Falconer's formula which purports to extract the share of variance attributable to genetics using twin studies. Owing to gene--environment interactions, the contributions of genetics and environment to phenotypic variance cannot be disentangled within naive correlation models.  We correct the correlation coefficients used in the formula to account for stochastic and potentially changing environments, and show the effects of non-additivity that prevent simple weithted-averaging across environments.

We show how Falconer's formula is regime specific (hence necessarily biased in a dynamic environment) and how the population-level twin correlation must be a mixture over regimes. We discuss the mathematical conditions under which conventional estimates produces biases for the contribution of genetics.

We derive two-sided bounds for the unconditional heritability: it lies between the lowest and the highest regime-specific values, each scaled down by an attenuation factor set by the dispersion of trait means across environments, so that it can be arbitrarily small even when heritability is uniformly high within every environment.

\end{mdframed}

Falconer's formula aims to estimate the proportion of the variance of a trait that is attributable to genetics. It rests on two assumptions: that genetic contributions to the variance are additive, and that environmental contributions are identical for monozygotic (MZ) and dizygotic (DZ) twins. A heritability so obtained is specific to the environment in which it was measured, never general. As we will show, a proper methodology weights the regime-specific quantities by the proportion (of the population, or of time) spent in each environment.

\subsubsection*{Falconer's bias} 
 A heritability measured within one environment, or within a narrow range of environments, exceeds the one that holds across the wider range a population actually experiences (see (\ref{eq:heritability_bias})). The same trait, in the same population, yields a lower value once the dispersion across environments is counted.

%The heritability of a trait tends to appear higher in extreme, high-risk environments, which inflates the estimate obtained via Falconer's methodology. The same trait, in the same population, would yield a much lower heritability under low-risk environments. 
Among the consequences of the correction, we note that twin studies of heredity, being environment dependent, may be designed in a way that overstates heritability relative to reality, owing to a statistical artifact \cite{plomin2019blueprint,selzam2019comparing}; they would therefore understate the effect of interventions that change the environment.

\subsubsection*{Other problems} There are three additional sources of inflation that we briefly discuss next as they are well know; we add them to put our contribution in context.

First, MZ twins plausibly share more of their environment than DZ twins do; under Falconer's assumptions that excess resemblance would be directly attributed to genes.

Second, genetic factors that shape family environments or cultural practices are themselves transmitted across generations and may count as heritability. 

Third, genomic estimates obtained from unrelated individuals are consistently lower than twin-based estimates for the same traits in comparable populations. Non-additive variance (dominance and epistasis), which genomic methods do not capture, cannot account for the difference: the bulk of the genetic variance in complex traits is additive \cite{hivert2021estimation}. Whole-genome sequencing, which captures the rare variants missed by genotyping, narrows the gap without in general closing it \cite{wainschtein2022}, and estimators constructed to exclude environmental confounding return values well below twin estimates \cite{young2018}. The residual is consistent with an inflation of twin-based heritability, that is, environmental variance counted as additive genetic variance.

Our probabilistic representation can be generalized to formalize observations in the medical literature; for instance, type 2 diabetes, non-familial cancer, and cardiovascular disease are considered both heritable and environment dependent, but such effects, while informally noted, have not been rigorously and quantitatively decoupled in the research literature.

\section*{Background}

The phenotypic expression of a trait manifests variably among individuals in a population. This variation can result from one or many conditions, genetic and environmental, that act on the phenotype. The average of these squared variations (adjusted by the mean) makes the trait variance, a term introduced by Fisher in 1918 \cite{fisher1918correlation}. (Variance $\mathbb{V}(.)$ is taken here as the standard second central moment, $\mathbb{V}(X) = \mathbb{E}\left[(X - \mu)^2\right]$, where $X$ is the trait value and $\mu$ the population mean.) Since most human traits are modulated by many independent and additive conditions, the total variance of the trait in a population is the sum of the variances contributed by each of these conditions. This additivity allows for the partitioning of the total variance of a trait.

The total phenotypic variance of a trait is divided between the genetic contributions $V_G$, namely additive ($A$), dominance ($D$) and epistatic ($I$), and the environmental contributions, common or shared ($C$) and individual or non-shared ($E$):
$$V_{P}=V_{A}+V_{D}+V_{I}+V_{C}+V_{E}.$$

Heritability is the share of phenotypic variance attributed to genetics in a given population. There are two types: 1) broad-sense heritability, $H^2=V_{G}/V_{P}$, measures the total genetic contribution, including dominance and gene--gene interactions; and 2) narrow-sense heritability, $h^2=V_{A}/V_{P}$, measures only the additive effects of genes, the predictably inherited portion. Epigenetic variance is not captured under $V_{G}$; it is assigned to $V_{E}$ or to gene--environment interaction. Write $c^2=V_{C}/V_{P}$ and $e^2=V_{E}/V_{P}$ for the proportions of the shared and non-shared environment.

Falconer's formula assumes that MZ and DZ twins have the same $V_{C}$, that $V_{G}=V_{A}$, and hence that $h^2+c^2+e^2=1$. Let $r_{MZ}$ and $r_{DZ}$ denote the correlations for the trait within monozygotic and dizygotic twin pairs, respectively. Under this model,
\begin{align*}
h^2 &= 2\left(r_{\mathrm{MZ}} - r_{\mathrm{DZ}}\right),\\
c^2 &= 2\,r_{\mathrm{DZ}} - r_{\mathrm{MZ}},\\
e^2 &= 1 - r_{\mathrm{MZ}}.
\end{align*}

If MZ twins share more of their environment than DZ twins do, the excess is attributed to $V_{A}$ rather than to $V_{C}$: heritability is overestimated and the common environmental component underestimated by a corresponding amount.

Twin studies compare the mean pairwise correlation between identical twins (assumed to share all their genes) with that between fraternal twins (assumed to share $\frac{1}{2}$). The fraternal pairs serve as control (in order to extract the ``environmental'' factors). But MZ twins share their whole genome \textit{and}, at least early in life, their environment. Separating the two contributions becomes nearly impossible. Twins separated at birth, a rare occurrence, hardly solve the problem: 1) they shared the same \textit{in utero} environment, and 2) adoptive placement is not (usually) random, since agencies select on socioeconomic status and parental stability.

Genomic studies estimate heritability in its narrow-sense from measured variants across thousands of individuals. There are two distinct outputs. 
\begin{itemize}
	\item SNP heritability, $h^2_{\mathrm{SNP}}$, is the share of variance captured additively by genotyped variants. It excludes dominance and epistasis and lies below broad-sense heritability. 
	\item The polygenic score, as a predictor, is built from the estimated additive effect of each variant. It rests on statistical association rather than biological causation and says nothing about how the variants produce differences in a specific trait. %it can absorb the inherited environments described above.
\end{itemize}
For instance, for type 2 diabetes (T2D), in populations of similar ancestry, $h^2_{\mathrm{SNP}}$ is much lower than the twin-derived heritability \cite{mahajan2018,willemsen2015}.

The difference between the higher estimates from twin and family studies and the lower ones from genome-based studies is called ``missing heritability''. Either twin estimates are systematically too high or genomic estimates miss real genetic contribution. The first genomic methods targeted common variants and, mostly for technical reasons, ignored rare ones; sequencing has since recovered part of the difference, and the evidence cited in the introduction leaves a substantial role for overestimation, attributable to environmental influences and gene--environment interactions that remain difficult or impossible to measure.

Heritability describes the variation of a trait in a population, not in an individual, and depends on the environment in which it was evaluated. For a given trait it therefore changes from one population to another and from one environment to another.

\smallskip
That heritability is specific to a population and an environment is not new \cite{lewontin1974analysis}. Moderated twin models let the variance components depend on a measured environmental variable \cite{purcell2002variance}, and such moderation has been documented, for instance for IQ and socioeconomic status \cite{turkheimer2003socioeconomic}. What we add is the probabilistic statement: the correlation entering Falconer's formula is a mixture over regimes, measured or not, with an explicit expression for the resulting bias plus the ability, in some conditions, to establish an upper and lower bound.

The convention is to apply Falconer's formula \cite{falconer1996introduction, falconer1965inheritance}: 
\begin{equation}
h^2=2\left(r_{MZ}-r_{DZ}\right),
\end{equation}
where $r$ is the Pearson correlation within pairs. In what follows we write $\rho_m$ for $r_{MZ}$ and $\rho_d$ for $r_{DZ}$, and $\rho_z$ generically, $z$ indexing zygosity. The notation $h^2$ is historical: $h$ is Wright's path coefficient from genotype to phenotype, and the formula is used for $h^2$ directly.

Assume further that $\rho_z$ arises from a linear dependence with Gaussian errors, the standard (and simplistic) framework commonly used. 

Because of such assumptions, the $h^2$ approach is not without controversy. A critique by \cite{gordon2015heritability} argues, among other objections, that $h^2$ assumes the effects of genes are linearly additive, ignoring convexity effects necessarily associated with the expectation operator (that is, Jensen's inequality). Accordingly, in this piece we set aside the rationale behind the derivation of $h^2$ and focus on $\rho$.

The problem at hand is that correlation is \textit{conditional} and in psychology (and other) accounts is typically conflated with the unconditional, see the review in \cite{ritchie2015intelligence} as well as \cite{selzam2019comparing}. As we will see, the math produces somewhat different results.

\subsubsection*{Example} 
Consider the heritability of diabetes under the following two conditions.
\begin{itemize}
	\item Environment A: Minneapolis. The correlation between identical twins is 0.80, and that between fraternal twins is 0.40.
\item Environment B: The Kalahari Desert. Both correlations are equal, so Falconer's $h^2$ is 0.
\end{itemize}

Now add environments $c, d, \dots$. What would $h^2$ be?

The unconditional correlation is clearly different (here much lower than the conditional) -- either because the environment might change (you might end up spending some time in a desert) or because you might do something about the exposure, say join a Tuesday and Thursday evening cycling club.\footnote{Note that the same applies to intelligence. Intelligence in an academic environment  has different attributes than the one in a more organic one, say, programming, where tasks are different --unless one accepts at face value the highly hand-waved $g$ theory of domain-general intelligence (see \cite{taleb2019fooled}) \textit{and} that such a theory can hold under nonlinearity of outcomes and payoffs.}

\section*{Probabilistic Mixing}

Now, for some formalism, consider a continuous mixing of distributions, $\mathcal{D}_\omega$. The vector $\mathbf{X}=(X_1, X_2)$ (two-dimensional)\footnote{We note that stochastic environments under a probability structure and variable environments in known proportions yield the same effective result. For instance spending randomly half the time in either Environment A or Environment B has the same effect mathematically as doing so deterministically}.

$\mathbf{X} \sim \mathcal{D}_\omega$ with proportion $g(\omega)$ (or probability).

The unconditional characteristic function is $\chi_{\mathbf{t}}\triangleq\mathbb{E}_\omega\left( \mathbb{E}_{\mathbf{X}}\left(e^{i\, \mathbf{t}\cdot \mathbf{X}(\omega)}\right)\right),$ 
and the conditional one is $\chi_{\mathbf{t}}(\omega) \triangleq \mathbb{E}_{\mathbf{X}}\left(e^{i\, \mathbf{t}\cdot \mathbf{X}(\omega)}\right). $

Let $g$ be a distribution of continuous states indexed by $\omega$, and $f(\mathbf{x}\mid\omega)$ the density of $\mathcal{D}_\omega$: $\chi_{\mathbf{t}}=\int_0^{\infty} g(\omega)\int_{\mathbb{R}^2} e^{i\, \mathbf{t}\cdot \mathbf{x}} f(\mathbf{x}\mid\omega)\, d\mathbf{x}\, d \omega$, with $\int_0^{\infty} g(\omega) d \omega=1$ (we can discretize later).
\smallskip

What is the correlation in that situation? For all distributions (though the meaning is weakened outside the Gaussian), it is defined as, writing $\rho_z= \rho_z\left(X_1, X_2\right)$ for the pair correlation where $z$ is an index indicating zygosity, $z\in\{m,d\}$:
\begin{multline}
	\rho_z \text { (unconditional) } \triangleq\\
	 \frac{\mathbb{E}\left(\left(X_1-\mu_1\right)\left(X_2-\mu_2\right)\right)}{\sqrt{\mathbb{E}\left(\left(X_1-\mu_1\right)^2\right) \mathbb{E}\left(\left(X_2-\mu_2\right)^2\right)}},
\end{multline}
which can be calculated using the log characteristic functions as
\begin{equation}
	\rho_z=\frac{(-i)^2 \frac{\partial^2 \log \left(\chi_t\right)}{\partial\left(t_1\right) \partial\left(t_2\right)}}{\sqrt{\frac{\partial^2 \log \left(\chi_t\right)}{\partial\left(t_1\right)^2} \frac{\partial^2 \log \left(\chi_t\right)}{\partial\left(t_2\right)^2}}} \bigg|_{t_1, t_2=0}.
\end{equation}

We consider the Gaussian Case:
\begin{multline}
	\chi\left(t_1, t_2\right)=\\
	\int_0^{\infty} g(\omega) \exp \bigg(i\left(t_1 \mu_1(\omega)
	+t_2 \mu_2(\omega)\right)-t_1 t_2 \rho_z(\omega) \sigma_2(\omega) \sigma_1(\omega)\\
	-\frac{1}{2} t_1^2 \sigma_1(\omega)^2-\frac{1}{2} t_2^2 \sigma_2(\omega)^2\bigg) d \omega.
\end{multline}

Thus,
\begin{small}
\begin{dmath}
	 \rho_z=\\
	 \frac{
	 	 \begin{split}
	 	 \int_0^{\infty} g(\omega)\left(\mu_1(\omega) \mu_2(\omega)+\rho_z(\omega) \sigma_1(\omega) \sigma_2(\omega)\right) d \omega\\
	 -\left(\int_0^{\infty} g(\omega) \mu_1(\omega) d \omega\right) \int_0^{\infty} g(\omega) \mu_2(\omega) d \omega
	 \end{split}}
{
\begin{split}
\sqrt{\int_0^{\infty} g(\omega)\left(\mu_1(\omega)^2+\sigma_1(\omega)^2\right) d \omega -\left(\int_0^{\infty} g(\omega) \mu_1(\omega) d \omega\right)^2}\\
\times \; \sqrt{\int_0^{\infty} g(\omega)\left(\mu_2(\omega)^2+\sigma_2(\omega)^2\right) d \omega-\left(\int_0^{\infty} g(\omega) \mu_2(\omega) d \omega\right)^2}
\end{split}
}
\end{dmath}
\end{small}

\section*{Discrete regimes}
Let us simplify the setting and discretize to $n$ separable regimes for a bivariate Gaussian, with the regimes indexed by $i$ and probabilities (weights) $\omega_i$ satisfying $\sum_{i=1}^n \omega_i=1$:
\begin{equation}
\mathbf{X}=(X_1,X_2)  \sim \mathcal{N}\left[\left\{\mu_{1, i}, \mu_{2, i}\right\},\left\{\sigma_{1, i}, \sigma_{2, i}\right\}, \rho_i\right] \; \text{w.p.} \;\omega_i.
\end{equation}
And the characteristic function:

\begin{dmath}
\chi(t_1,t_2)=\sum _{i=1}^n \omega _i \exp \left(i \left(t_1 \mu _{1,i}+t_2 \mu _{2,i}\right)-t_1 t_2 \rho _i \sigma _{2,i} \sigma _{1,i}-\frac{1}{2} t_1^2 \sigma _{1,i}^2-\frac{1}{2} t_2^2 \sigma _{2,i}^2\right).
\end{dmath}
so the correlation across states for pair $z$
%\begin{mdframed}
%\begin{dmath}
%\rho_z=
%{
%\frac{
%\begin{split}
%\sum _{i=1}^n \omega _i \left(\mu _{1,i} \mu _{2,i}+\rho _i \sigma _{1,i} \sigma _{2,i}\right)\\
%-\left(\sum _{i=1}^n  \omega _i \mu _{1,i}\right) \sum _{i=1}^n  \omega _i \mu _{2,i}\end{split}}
%{\begin{split}\sqrt{\sum _{i=1}^n \omega _i \left(\mu _{1,i}^2+\sigma _{1,i}^2\right)-\left(\sum _{i=1}^n  \omega _i \mu _{1,i}\right){}^2} \\
%\sqrt{\sum _{i=1}^n \omega _i \left(\mu _{2,i}^2+\sigma _{2,i}^2\right)-\left(\sum _{i=1}^n  \omega _i \mu _{2,i}\right){}^2}
%\end{split}}.
%}
%\label{eq:discrete}
%\end{dmath}	
%\end{mdframed}

\begin{mdframed}
\begin{dmath}
\small
\rho_z=
{
\frac{
\begin{split}
\sum_{i=1}^n \omega_{z,i} \left(\mu_{z,1,i}\, \mu_{z,2,i}+\rho_{z,i}\, \sigma_{z,1,i}\, \sigma_{z,2,i}\right)\\
-\left(\sum_{i=1}^n \omega_{z,i}\, \mu_{z,1,i}\right) \left(\sum_{i=1}^n \omega_{z,i}\, \mu_{z,2,i}\right)
\end{split}}
{\begin{split}
\sqrt{\sum_{i=1}^n \omega_{z,i} \left(\mu_{z,1,i}^2+\sigma_{z,1,i}^2\right)-\left(\sum_{i=1}^n \omega_{z,i}\, \mu_{z,1,i}\right)^2} \\
\times\, \sqrt{\sum_{i=1}^n \omega_{z,i} \left(\mu_{z,2,i}^2+\sigma_{z,2,i}^2\right)-\left(\sum_{i=1}^n \omega_{z,i}\, \mu_{z,2,i}\right)^2}
\end{split}}.
}
\label{eq:discrete}
\end{dmath}
\end{mdframed}

\begin{remark}
We note the following central property of mixture distributions: the non-addidivity of correlation. While the mean is a linear combination of the various means using regime weights (which also holds for raw moments, correlation includes significant cross terms.
\end{remark}

To illustrate, take for simplicity two equally weighted regimes, $R_1$ and $R_2$: the pair $(X_1,X_2)$ is drawn with probability $\frac{1}{2}$ from each of two bivariate Gaussians,
\begin{equation}
f_{\mathcal{P}}(x_1,x_2) = \tfrac{1}{2}\, \phi\!\left(x_1,x_2;\, \boldsymbol{\mu}_{R_1}, \boldsymbol{\Sigma}_{R_1}\right) + \tfrac{1}{2}\, \phi\!\left(x_1,x_2;\, \boldsymbol{\mu}_{R_2}, \boldsymbol{\Sigma}_{R_2}\right),
\end{equation}
where $\phi$ is the bivariate Gaussian density and, for regime $R_k$, $k \in \{1,2\}$,
\begin{equation}
\boldsymbol{\mu}_{R_k} = \begin{pmatrix} \mu_{1,R_k} \\ \mu_{2,R_k} \end{pmatrix},
\end{equation}

\begin{equation}
\boldsymbol{\Sigma}_{R_k} = 
\begin{pmatrix}
\sigma_{1,R_k}^2 & \rho_{R_k}\, \sigma_{1,R_k}\, \sigma_{2,R_k} \\
\rho_{R_k}\, \sigma_{1,R_k}\, \sigma_{2,R_k} & \sigma_{2,R_k}^2
\end{pmatrix}.
\end{equation}
For each variable $j \in \{1,2\}$, define the difference in means between the two regimes and the average variance across them:
\begin{equation}
\Delta_{\mu_j} \triangleq \mu_{j,R_1}-\mu_{j,R_2}, \qquad
\sigma_j^2 \triangleq \frac{\sigma_{j,R_1}^2+\sigma_{j,R_2}^2}{2}.
\end{equation}
The mean is the average of the regime means,
\begin{equation}
\mathbb{E}(\mathbf{X}) = \left( \frac{\mu_{1,R_1}+\mu_{1,R_2}}{2},\; \frac{\mu_{2,R_1}+\mu_{2,R_2}}{2} \right),
\end{equation}
whereas the correlation is
\begin{equation}
\rho = \frac{\Delta_{\mu_1}\Delta_{\mu_2} + 2\,\rho_{R_1}\sigma_{1,R_1}\sigma_{2,R_1} + 2\,\rho_{R_2}\sigma_{1,R_2}\sigma_{2,R_2}}
{\sqrt{\Delta_{\mu_1}^2 + 4\,\sigma_1^2}\;\sqrt{\Delta_{\mu_2}^2 + 4\,\sigma_2^2}},
\label{eq:tworegimes}
\end{equation}
and not $\frac{1}{2}\left(\rho_{R_1}+\rho_{R_2}\right)$. The two coincide when the means and the variances are the same in both regimes 
($\Delta_{\mu_1}=\Delta_{\mu_2}=0,\quad
\sigma_{1,R_1}=\sigma_{1,R_2},\quad
\sigma_{2,R_1}=\sigma_{2,R_2}$).
 Otherwise the product $\Delta_{\mu_1}\Delta_{\mu_2}$ moves the correlation toward $+1$ when the two means shift in the same direction and toward $-1$ when they shift in opposite directions, and, by convexity, unequal variances tilt it toward the correlation of the more variable regime.

So, returning to Equation \ref{eq:discrete}, under the (extremely stretched) assumption of homoskedasticity and same mean across regimes, the cross terms disappear, so the unconditional correlation simplifies to a linear combination of states:
\begin{equation}
	\label{eq:linear}
	\rho_z =\sum_{i=1}^n \omega_i \rho_i.
\end{equation}

Applying Falconer's formula to the unconditional correlations, and writing $h_i^2=2\left(\rho_{m,i}-\rho_{d,i}\right)$ for the regime-specific value,
\begin{equation}
	h^2 = 2\left(\rho_m-\rho_d\right)=\sum_{i=1}^n \omega_i h_i^2 .
	\label{eq:h2linear}
\end{equation}

%More generally, let the two twins be exchangeable within a regime ($\mu_{1,i}=\mu_{2,i}=\mu_i$, $\sigma_{1,i}=\sigma_{2,i}=\sigma_i$) and let MZ and DZ pairs share the same weights $\omega_i$. Then (\ref{eq:discrete}) gives

Next we will look at the effect of uneven means and variances across, but not \textit{within}, regimes. Let the twins be exchangeable within each regime, with identical conditional marginal means and variances for MZ and DZ pairs
($\mu_{1,i}=\mu_{2,i}=\mu_i$,
$\sigma_{1,i}=\sigma_{2,i}=\sigma_i$),
and let both zygosity groups share the same regime weights
$\omega_i$. Then (\ref{eq:discrete}) gives

\begin{equation}
	h^2=\frac{\sum_{i=1}^n \omega_i \sigma_i^2 h_i^2}{\sum_{i=1}^n \omega_i \sigma_i^2+V_\mu}, \quad V_\mu=\sum_{i=1}^n \omega_i \mu_i^2-\left(\sum_{i=1}^n \omega_i \mu_i\right)^2 .
	\label{eq:h2general}
\end{equation}

Write $W=\mathbb{E}_{\omega}(\sigma_i^2)$ (the expected variance taken over regimes with the weights $\omega_i$ as probabilities) and
$B=\mathbb{V}_{\omega}(\mu_i)=V_\mu$ (the variance of means across regimes).
The unconditional heritability decomposes into
two multiplicative terms:
\begin{equation}
h^2 =
\underbrace{\frac{W}{W+B}}_{\text{attenuation}}
\underbrace{\frac{\mathbb{E}_{\omega}(\sigma_i^2 h_i^2)}
{W}}_{\text{variance-weighted heritability}}.
\end{equation}

Hence we have the two-sided bound
\begin{equation}
\frac{W}{W+B}\min_i h_i^2
\leq h^2 \leq
\frac{W}{W+B}\max_i h_i^2.
\end{equation}

The discrepancy between the unconditional heritability
and the probability-weighted mean of the conditional
heritabilities is given by
\begin{mdframed}
\begin{equation}
h^2-\mathbb{E}_{\omega}(h_i^2)
=
\frac{
\operatorname{Cov}_{\omega}(\sigma_i^2,h_i^2)
-B\mathbb{E}_{\omega}(h_i^2)}
{W+B}.\label{eq:heritability_bias}
\end{equation}
\end{mdframed}
There are therefore two distinct effects: a reweighting owing to heteroskedasticity across regimes and an attenuation owing to the dispersion of regime means. The former can operate in either direction, whereas
the latter, for nonnegative regime-specific heritabilities, can only lower unconditional heritability.

In particular, even when heritability is invariant
across regimes, say $h_i^2=h_0^2$ for all $i$, we have
\begin{equation}
h^2=\frac{h_0^2}{1+B/W}.
\end{equation}
Thus the unconditional heritability can be arbitrarily
small even when heritability is uniformly high across
all conditional environments.

Where does the attenuation go? Writing $c_i^2=2\rho_{d,i}-\rho_{m,i}$ for the share of phenotypic variance attributable to the shared environment within
regime $i$, we obtain 
\begin{equation}
c^2=\frac{\mathbb{E}_\omega(\sigma_i^2 c_i^2)+B}{W+B}
\geq \frac{B}{W+B},
\end{equation}
assuming $c_i^2\geq 0$ for all $i$. Thus, the dispersion of environmental means alone sets a lower bound on the apparent contribution of the shared environment, even when the latter is zero within every regime.

\subsection*{Special illustrative case: two equally weighted regimes}
To illustrate once again, lxet $n=2$ and $\omega_1=\omega_2=\frac{1}{2}$, with exchangeable twins: mean $\mu_{R_k}$ and variance $\sigma_{R_k}^2$ in regime $R_k$, $k\in\{1,2\}$, and regime-specific heritability $h_{R_k}^2 = 2\left(\rho_{m,R_k}-\rho_{d,R_k}\right)$. Write $\Delta_\mu \triangleq \mu_{R_1}-\mu_{R_2}$. Then
\begin{equation}
W=\frac{\sigma_{R_1}^2+\sigma_{R_2}^2}{2}, \qquad B=\frac{\Delta_\mu^2}{4},
\end{equation}
the unconditional correlation for zygosity $z$ is
\begin{equation}
\rho_z=\frac{\Delta_\mu^2+2\,\rho_{z,R_1}\sigma_{R_1}^2+2\,\rho_{z,R_2}\sigma_{R_2}^2}{\Delta_\mu^2+2\left(\sigma_{R_1}^2+\sigma_{R_2}^2\right)},
\end{equation}
and the unconditional heritability is
\begin{dmath}
h^2=\frac{2\left(\sigma_{R_1}^2 h_{R_1}^2+\sigma_{R_2}^2 h_{R_2}^2\right)}{2\left(\sigma_{R_1}^2+\sigma_{R_2}^2\right)+\Delta_\mu^2}\\
=\underbrace{\frac{2\left(\sigma_{R_1}^2+\sigma_{R_2}^2\right)}{2\left(\sigma_{R_1}^2+\sigma_{R_2}^2\right)+\Delta_\mu^2}}_{\text{attenuation}}\;
\underbrace{\frac{\sigma_{R_1}^2 h_{R_1}^2+\sigma_{R_2}^2 h_{R_2}^2}{\sigma_{R_1}^2+\sigma_{R_2}^2}}_{\text{variance-weighted heritability}}.
\end{dmath}
The two-sided bound becomes
\begin{dmath}
\frac{2\left(\sigma_{R_1}^2+\sigma_{R_2}^2\right)}{2\left(\sigma_{R_1}^2+\sigma_{R_2}^2\right)+\Delta_\mu^2}\,\min\left(h_{R_1}^2,h_{R_2}^2\right)\;\leq\; h^2\;\\
\leq\;\frac{2\left(\sigma_{R_1}^2+\sigma_{R_2}^2\right)}{2\left(\sigma_{R_1}^2+\sigma_{R_2}^2\right)+\Delta_\mu^2}\,\max\left(h_{R_1}^2,h_{R_2}^2\right),
\end{dmath}
and the discrepancy with the average of the two regime heritabilities is
\begin{dmath}
h^2-\frac{h_{R_1}^2+h_{R_2}^2}{2}\\
=\frac{2\left(\sigma_{R_1}^2-\sigma_{R_2}^2\right)\left(h_{R_1}^2-h_{R_2}^2\right)-\Delta_\mu^2\left(h_{R_1}^2+h_{R_2}^2\right)}{2\left[2\left(\sigma_{R_1}^2+\sigma_{R_2}^2\right)+\Delta_\mu^2\right]}.
\end{dmath}
With equal variances, $\sigma_{R_1}=\sigma_{R_2}=\sigma$, this reduces to
\begin{equation}
h^2=\frac{h_{R_1}^2+h_{R_2}^2}{2}\cdot\frac{1}{1+\Delta_\mu^2/\left(4\sigma^2\right)}.
\end{equation}

\subsection*{Consequences}
Two consequences follow. First, $h^2 \leq \max_i h_i^2$: the regime with the highest heritability is an upper bound, and high-variance regimes dominate the average. Second, $h^2$ decreases in $V_\mu$, the dispersion of regime means: % a study that samples a narrower range of environments than the population to which its result is applied overstates heritability for that population, and one that samples a wider range understates it.
A study confined to a single regime can err in either direction, since
\begin{equation}
h_k^2-h^2 =
\frac{B h_k^2+
\mathbb{E}_\omega[\sigma_i^2(h_k^2-h_i^2)]}
{W+B}.
\end{equation} 

What holds in general is that the variance-weighted mean of the regime-specific values exceeds the unconditional heritability by the factor $(W+B)/W$: ignoring the dispersion of means across environments overstates heritability on average.\endnote{Remark suggested by Claude and ChatGPT in response to Pavan Rikkula and Jose Storopoli.}\endnote{\textit{Distributional generality:} Although we have used Gaussian mixtures for analytical convenience, the preceding results are distribution-free, subject
to the existence of finite second moments and nonzero marginal variances. They alternatively follow directly from the laws of total covariance and total variance:
%\begin{align}
%\operatorname{Cov}(X_1,X_2)
%&=\mathbb{E}_{\omega}
%  [\operatorname{Cov}(X_1,X_2\mid\omega)]
%  \nonumber\\
%&\quad+\operatorname{Cov}_{\omega}
%  (\mu_1(\omega),\mu_2(\omega)),\\
%\mathbb{V}(X_j)
%&=\mathbb{E}_{\omega}
%  [\mathbb{V}(X_j\mid\omega)]
%  +\mathbb{V}_{\omega}(\mu_j(\omega)).
%\end{align}
}
	\section*{Applicability and Further Research}
We presented a modification of the correlation entering Falconer's $h^2$, the standard method for extracting ``heritability'', in order to accommodate its environmental dependence. Where the standard formula treats the environmental contribution as a single constant, the regime representation lets it vary and weights each environmental state by its share in the population under study. The resulting ``unconditional'' heritability is an average over the states that apply to that population; it is not a property of the trait.

The correction is unnecessary for some traits and decisive for others. Monozygotic twins are almost always concordant for natural eye color, regardless of the population of origin (Albanian, French, Tunisian) or the place of residence. nearly all variation among individuals is attributable to genetic differences. In the notation above, $\rho_i$ is regime invariant and the mixture (\ref{eq:linear}) simplifies to one single state.

Type 2 diabetes behaves differently. Pooled over eight twin registers in Denmark, Finland, Norway, the Netherlands, Spain, Sweden, the United Kingdom and Australia (nearly 35,000 pairs), the heritability of liability was estimated at 0.72 \cite{willemsen2015}; the Washington State Twin Registry shows an age dependence: it gives 0.52 for twins over 45 and no detectable genetic contribution under 45 \cite{avery2019}. 
Raw concordance across populations is uninformative there. %, since it rises mechanically with prevalence at a fixed correlation in liability; here the liability-scale estimates themselves differ. 
Concordance among fraternal twins is also substantial, in some studies approaching that of identical twins,
% CITATION NEEDED for the DZ concordance claim
which, together with the variation across populations, indicates an important contribution of shared environmental factors.

Environmental contributions are stochastic and vary across populations and individuals; their effect on heritability cannot be reduced to one constant.

This broader --and more realistic-- measure has the potential to revise some of the results assumed standard in IQ (intelligence quotient) heritability theories (based on a set of specific exams), and perhaps to temper some circulating racial theories. But we also see applicability in the medical fields, as a quantitative way to account for the effect of ``lifestyle modifications'' on ailments deemed to have strong heritability. 

For instance, \cite{luo2023accelerometer} examines the effect of moderate-to-vigorous-intensity physical activity (MVPA) on type 2 diabetes (T2D) and finds that the association between physical activity and T2D was consistent across genetic risk strata, while the absolute risk reduction from MVPA was largest for those at high genetic risk; exercisers with unfavorable genetics had lower T2D risk than nonexercisers with favorable genetics. This indicates that the heritability of T2D, though deemed extremely heritable, is severely \textit{regime dependent}, and reformulating heritability as regime-conditional would clarify such results. 

A generalization of this approach (using probabilistic regime combinations) would be effective in bringing some clarity to discussions of heritability.

\theendnotes

\end{document}